\documentclass{raa}
\usepackage{graphicx,times}
\usepackage{amsmath,amssymb}
\usepackage{natbib}
\usepackage{booktabs}
\usepackage{microtype}
\setcitestyle{aysep={}}

\usepackage[hidelinks]{hyperref}
\newcommand{\doilink}[2]{\href{#1}{#2}}

\begin{document}

\title{Analytical Diagnostics of Scattering Polarization in the Na\,{\sc i} D$_2$ and Sr\,{\sc i} 4607~\AA\ Solar Lines}

\volnopage{(RAA) -- {\bfseries Accepted for publication}}
\setcounter{page}{1}

\author{Rana Alselami, S. Qutub, and M. Derouich$^{\star}$}

\institute{Department of Astronomy and Space Science, Faculty of Science, King Abdulaziz University, Jeddah 21589, Saudi Arabia\\[4pt]
$^{\star}$Corresponding author: {\it aldarwish@kau.edu.sa}, {\it derouichmoncef@gmail.com}\\[6pt]
{\bfseries Accepted for publication in Research in Astronomy and Astrophysics (RAA)}}

\date{Accepted for publication in Research in Astronomy and Astrophysics (RAA)}

\abstract{
The linear polarization observed in the second solar spectrum provides
a sensitive diagnostic of weak and unresolved magnetic fields in the
quiet solar atmosphere. We develop an analytical density-matrix treatment
of scattering polarization in the Na\,{\sc i} D$_2$ (5890~\AA) and
Sr\,{\sc i} (4607~\AA) resonance lines, representing two distinct atomic
systems with nonzero and zero electron spin, respectively.
The statistical equilibrium equations are solved analytically, accounting for anisotropic radiative pumping, collisions with neutral hydrogen, and the Hanle effect in a magnetic field of arbitrary orientation.
For Na\,{\sc i}, the populations of the two upper fine-structure levels
are explicitly coupled through collisional transfer, with radiative
excitation through both D$_1$ and D$_2$ transitions, while hyperfine
structure is neglected.
We obtain closed-form analytical expressions for the rank-two atomic
alignment, $\rho^2_0(\theta_B)$, as a function of magnetic-field
inclination, and subsequently perform an analytical average over
isotropically distributed microturbulent magnetic-field directions.
The solutions reveal an important distinction between the two atomic
systems: for the spin-zero Sr\,{\sc i} transition, the collisional
relaxation of atomic alignment is governed solely by the depolarization
rate $D^{(2)}$, whereas for Na\,{\sc i} D$_2$, it involves both
$D^{(2)}$ and fine-structure population-transfer rates.
Moreover, population redistribution between the Na\,{\sc i}
fine-structure levels introduces an additional contribution to
the fractional alignment.
The resulting analytical expressions explicitly separate the effects
of radiative anisotropy, collisional relaxation, population transfer,
and magnetic precession on the atomic alignment and emergent linear
polarization $Q/I$. This framework establishes a unified analytical
description of the Hanle effect for these two atomic systems and
provides useful benchmarks for more comprehensive non-LTE polarized
radiative-transfer calculations.
}

\authorrunning{R. Alselami, S. Qutub \& M. Derouich}
\titlerunning{Analytical Diagnostics of Scattering Polarization} 
\maketitle

\section{Introduction}\label{sec:intro}

The magnetic field of the quiet solar atmosphere is predominantly weak, intricately structured on sub-resolution spatial scales, and characterized by highly mixed polarities within a single resolution element \citep{Stenflo1982, Trujillo2004}.
Under such conditions, ordinary Zeeman-effect diagnostics become inefficient or entirely blind to hidden
turbulent flux.  Scattering of anisotropic radiation produces linear polarization in spectral lines. Observed near the solar limb, the spectrum of this scattering polarization, $Q/I$ as a function of wavelength, is known as the second solar spectrum (SSS; \citealt{StenfloKeller1997}). Scattering polarization provides a complementary probe: it is generated by atomic level polarization (population imbalances and coherences among magnetic sublevels) and is modified by the Hanle effect even when the field has no net orientation \citep[e.g.,][]{Stenflo1994, Landi2004, Gandorfer2000, Trujillo2004, Derouich2006}.

At the limb, the heliocentric angle $\theta$, the angle between the line of sight and the local vertical, approaches $90^{\circ}$, so that $\mu=\cos\theta\rightarrow0$ and the geometrical factor of scattering polarization is largest; the anisotropy of the illuminating radiation itself is set by the angular distribution of the incident intensity. The SSS looks quite different from the intensity spectrum: a line that is strong in Stokes $I$ may be almost unpolarized, while a weak intensity feature may show a clear $Q/I$ peak. Its formation depends on the radiation anisotropy, on collisions, on the magnetic field, and on non-local thermodynamic equilibrium (non-LTE) radiative transfer.

Two resonance lines illustrate the underlying physics particularly well. The Sr\,{\sc i} 4607~\AA\ line is a classical photospheric Hanle diagnostic. It arises from the singlet transition $5s^2\,{}^1S_0 \rightarrow 5s5p\,{}^1P_1$, the spin-zero reference case of resonance scattering polarization, and has been used repeatedly to test Hanle models of the quiet photosphere \citep[e.g.,][]{Stenflo1982, FaurobertScholl1993, Trujillo2004, Shchukina2011, Zeuner2022}. The Na\,{\sc i} D$_2$ line at 5890~\AA, produced by $3s\,{}^2S_{1/2} \rightarrow 3p\,{}^2P_{3/2}$, involves electron spin and fine structure, so that its atomic structure differs from that of Sr\,{\sc i} \citep[e.g.,][]{Stenflo2001, Landi2004}. Sodium also has a nuclear spin, and the resulting hyperfine structure affects the scattering polarization of both D lines \citep{Landi1998, AlsinaBallester2021};  it is neglected here in order to obtain analytical expressions that isolate the effects of fine-structure population transfer, collisions, and the Hanle effect on the D$_2$ alignment. Interest in these lines has been renewed by 4-m class spectropolarimetry with the Daniel K. Inouye Solar Telescope \citep[DKIST;][]{Rimmele2020}, whose Critical Science Plan targets the weak, tangled fields of the quiet Sun \citep{Rast2021}, and by high-sensitivity measurements with the Zurich Imaging Polarimeter (ZIMPOL) at the IRSOL observatory in Locarno, Switzerland \citep{Ramelli2010}. With DKIST/ViSP, scattering polarization in Sr\,{\sc i} 4607~\AA\ has now been mapped at sub-arcsecond resolution in the quiet Sun \citep{Zeuner2025, Zeuner2026}, and its disk-center signal has been compared with 3D radiative transfer calculations \citep{Zeuner2024}. Using such data requires separating magnetic depolarization from collisional depolarization and from line-formation effects.

In this paper we derive closed-form solutions for the scattering polarization of the two lines in the irreducible spherical tensor formalism of the atomic density matrix. We solve the steady-state statistical equilibrium equations for the multipoles $\rho^k_q$ with anisotropic radiative pumping (through the radiation tensor $\mathcal{J}^2_0$), isotropic collisions with neutral hydrogen (depolarization and fine-structure population transfer), and the Hanle effect of a magnetic field of arbitrary orientation, followed by an average over an isotropic microturbulent field. For Na\,{\sc i}, we explicitly couple the rank-zero populations of both fine-structure levels via collisions and include D$_1$ radiative pumping; the Sr\,{\sc i} model remains two-level.  Hyperfine structure, inelastic collisions, and radiative transfer effects are not included; the effect of inelastic collisions is estimated in Sect.~\ref{subsec:tensorial_see}, and the limitations due to the other two are discussed in Sect.~\ref{sec:results}. Full non-LTE polarized radiative-transfer codes remain necessary for realistic modeling, but they mix the local atomic physics with the non-local radiation field. The algebraic expressions given here separate the individual factors that control the atomic alignment, and they provide well-defined analytical test cases, within the stated simplifying assumptions, for multilevel numerical codes.

\section{Density-Matrix Formalism and Statistical Equilibrium Equations}\label{sec:formalism}

\subsection{Irreducible Spherical Tensor Formalism}\label{subsec:tensorial_see}

We describe the excitation and polarization of the atoms by the atomic density matrix in the irreducible spherical tensor basis \citep[e.g.,][]{Sahal1977, Landi2004}. For a level of total angular momentum $J$ and additional quantum numbers $\alpha$, the multipoles $\rho^k_q(\alpha J)$, with $0\le k\le 2J$ and $-k\le q\le k$, are the irreducible spherical tensor components of the density matrix in the basis of the magnetic sublevels $\vert\alpha JM\rangle$ \citep{Blum1996, Landi2004}.
 The rank-zero component $\rho^0_0(\alpha J) = (2J+1)^{-1/2} \sum_M \langle \alpha J M \vert \rho \vert \alpha J M \rangle$ is proportional to the population of the level, $N(\alpha J)=\sqrt{2J+1}\,\rho^0_0(\alpha J)$. The rank-one components $\rho^1_q$ describe orientation, which is associated with circular polarization. The rank-two components $\rho^2_q$ describe alignment and, for $q\neq0$, coherences between sublevels with $M-M'=q$; they are responsible for the linear polarization ($Q$ and $U$) of scattered light and for its modification by the Hanle effect \citep[e.g.,][]{Trujillo2004, Derouich2006}.

In statistical equilibrium the multipoles obey
\begin{equation}
\frac{d\rho^k_q(\alpha J)}{dt} =
\left.\frac{d\rho^k_q(\alpha J)}{dt}\right|_{\rm rad} +
\left.\frac{d\rho^k_q(\alpha J)}{dt}\right|_{\rm mag} +
\left.\frac{d\rho^k_q(\alpha J)}{dt}\right|_{\rm coll} = 0,
\label{eq:see_general}
\end{equation}
with the quantization axis ($z$) along the local vertical. The radiative term describes anisotropic excitation and spontaneous emission. Stimulated emission is neglected because, in the optical solar spectrum, its rate is small compared with that of spontaneous emission: for a transition between an upper level $u$ and a lower level $\ell$, $B_{u\ell} \bar{J} \ll A_{u\ell}$, i.e., the mean number of photons per mode is $\bar n\ll1$ \citep[e.g.,][]{TrujilloBueno1999, TrujilloBueno2001, Landi2004}. The magnetic term describes the precession responsible for the Hanle effect \citep{Stenflo1994, Landi2004}, and the collisional term describes isotropic collisions with neutral hydrogen atoms \citep{Derouich2003a, Derouich2006, Derouich2020}.

Inelastic collisions with electrons, which cause collisional transitions between the lower and upper levels of the line, are neglected. Indeed, with the quantum close-coupling rates for Na\,{\sc i} $3s$--$3p$ \citep{Igenbergs2008} and Sr\,{\sc i} $5s^2\,{}^1S_0$--$5s5p\,{}^1P_1$ \citep{Dougan2025}, the de-excitation rates at 5800~K are $C_{u\ell}\simeq1.6\times10^{-7}\,n_e$ and $\simeq6.8\times10^{-8}\,n_e$~s$^{-1}$, respectively, with $n_e$ in cm$^{-3}$. In the solar atmospheric regions relevant for this work, the electron density reaches up to $n_e\sim10^{12}$~cm$^{-3}$ \citep[e.g.,][]{Fontenla1993, Cox2000}, so that $C_{u\ell}/A_{u\ell}\simeq2.6\times10^{-3}$ for Na\,{\sc i} D$_2$ and $\simeq3.4\times10^{-4}$ for Sr\,{\sc i} 4607~\AA. In addition, the rates of inelastic collisions with hydrogen are several orders of magnitude smaller than those with electrons \citep{Barklem2010}. Including these processes in the statistical equilibrium equations should reduce the fractional alignment by a fraction smaller than 1\%. 

\subsection{Radiative Excitation and Relaxation}\label{subsec:rad}

We consider a plane-parallel layer of atoms illuminated by the solar radiation field at the line frequency. In a stratified atmosphere the specific intensity depends on the direction of propagation, because the temperature and opacity change with height; the observed center-to-limb variation of the emergent intensity is one manifestation of this angular dependence. The radiation is assumed unpolarized, uniform, and cylindrically symmetric about the vertical, so that only the components $\mathcal{J}^0_0(\nu)$ and $\mathcal{J}^2_0(\nu)$ of the radiation tensor \citep[e.g.,][]{Landi2004} are non-zero \citep[][Eqs.~(1) and (2)]{Derouich2007}:
\begin{equation}
\mathcal{J}^0_0(\nu)=\frac{1}{2}\int_{-1}^{1} I(\nu,\mu)\,d\mu,\qquad
\mathcal{J}^2_0(\nu)=\frac{1}{4\sqrt{2}}\int_{-1}^{1}\left(3\mu^2-1\right) I(\nu,\mu)\,d\mu,
\label{eq:J00J20}
\end{equation}
where $I(\nu,\mu)$ is the specific intensity of the incident radiation and $\mu$ is the cosine of the angle between the ray and the local vertical. The ratio $\mathcal{J}^2_0/\mathcal{J}^0_0$ measures the anisotropy of the radiation field  at the height where the line forms; it is positive when radiation propagating near the vertical dominates, which is the usual case for photospheric lines.

Each radiative transition connects an upper level $(\alpha_u J_u)$ with a lower level $(\alpha_\ell J_\ell)$. The Na\,{\sc i} model includes the two fine-structure upper levels coupled through population transfer; Sr\,{\sc i} retains a single upper level. Since both lower levels are atomic ground levels, the only processes neglected are cascades into the upper levels from higher levels and absorption out of the upper levels. 
The radiative transfer and relaxation rates due to absorption and spontaneous emission are those of \citet{Landi2004} without stimulated emission \citep[see also][]{Sahal1977, TrujilloBueno1999}. The absorption rates are proportional to the Einstein coefficient $B_{\ell u}$ and to the multipoles $\mathcal{J}^{k}_{q}$; the emission rates are proportional to $A_{u\ell}$. For an isolated upper level, spontaneous decay has a rotationally invariant total rate, so that every upper-level multipole relaxes at the same rate $A_{u\ell}$ \citep{Landi2004}.

When the lower level is unpolarized ($\rho^k_q(\alpha_\ell J_\ell)=0$ for $k>0$), absorption feeds the upper-level population through $\mathcal{J}^0_0$ and the upper-level alignment through $\mathcal{J}^2_0$. The efficiency with which a transition $J_\ell\rightarrow J_u$ produces upper-level polarization of rank $k$ is measured by the polarizability factor  $w^{(k)}_{J_uJ_\ell}$ \citep{Landi2004},
with $w^{(0)}_{J_uJ_\ell}=1$; for the two lines studied here $w^{(2)}_{3/2,1/2}=1/\sqrt2$ and $w^{(2)}_{1,0}=1$. Unpolarized radiation has no rank-one component (that would require circular polarization), so absorption from an unpolarized lower level excites only the population ($k=0$) and the alignment ($k=2$) of the upper level; orientation ($k=1$) and the octupole ($k=3$, possible for $J_u=3/2$) are not excited. We therefore keep only $k=0$ and $k=2$.

\subsection{Collisional Depolarization and Population Transfer}\label{subsec:coll}

The level populations of the two resonance lines depend on inelastic collisions with electrons only weakly, through the small ratio $C_{u\ell}/A_{u\ell}$ (Sect.~\ref{subsec:tensorial_see}). The relaxation of their atomic alignment is controlled by elastic collisions with neutral hydrogen, which are two to three orders of magnitude more frequent than inelastic collisions with electrons in the layers where the lines form \citep{Derouich2020}. The Sr\,{\sc i} 4607~\AA\ line forms in the photosphere, whereas the Na\,{\sc i} D-line cores form in the upper photosphere and lower chromosphere \citep[e.g.,][]{Leenaarts2010}. Isotropic collisions act on the multipoles $\rho^k_q(\alpha J)$ in two ways: through depolarization within the level and through transfer of population and polarization between the fine-structure levels of the same term \citep{Derouich2003a, Derouich2007, Derouich2020, Qutub2025}:
\begin{equation}
\left.\frac{d\rho^k_q(\alpha J)}{dt}\right|_{\rm coll}
= - \mathcal{R}^{(k)}(\alpha J)\,\rho^k_q(\alpha J)
+ \sum_{J' \neq J} D^{(k)}(J' \rightarrow J, T)\,\rho^k_q(\alpha J'),
\label{eq:coll_general}
\end{equation}
where $D^{(k)}(J' \rightarrow J, T)$ is the polarization transfer rate of rank $k$ from level $J'$ to level $J$ (the population transfer rate for $k=0$), and $\mathcal{R}^{(k)}(\alpha J)$ is the total collisional relaxation rate of $\rho^k_q(\alpha J)$ \citep[][Eq.~(8)]{Qutub2025}:
\begin{equation}
\mathcal{R}^{(k)}(\alpha J) = \mathcal{D}^{(k)}(J, T) + \sum_{J' \neq J} \sqrt{\frac{2J'+1}{2J+1}}\;D^{(0)}(J \rightarrow J', T).
\label{eq:Rk_def}
\end{equation}
Here $\mathcal{D}^{(k)}(J,T)$ is the depolarization rate of rank $k$. The transfer rates obey the detailed balance relation \citep[][Eq.~(9)]{Qutub2025}
\begin{equation}
D^{(k)}(J \rightarrow J', T) = \frac{2J'+1}{2J+1}\,\exp\left(\frac{E_J - E_{J'}}{k_B T}\right)\,D^{(k)}(J' \rightarrow J, T),
\label{eq:detailed_balance_Dk}
\end{equation}
where $E_J$ and $E_{J'}$ are the energies of levels $J$ and $J'$.

Each rate is a Maxwellian average of the corresponding cross section over the relative velocity $v$ of the colliding pair. For the depolarization rate,
\begin{equation}
\mathcal{D}^{(k)}(J,T)=n_{\rm H}\int_0^\infty v\,\sigma^{(k)}(v)\,f(v,T)\,dv,
\label{eq:rate_average}
\end{equation}
where $f(v,T)$ is the Maxwell distribution of relative velocities. When the cross section varies as $\sigma^{(k)}(v)\propto v^{-\lambda}$, Eq.~\eqref{eq:rate_average} gives $\mathcal{D}^{(k)}\propto n_{\rm H}\,T^{(1-\lambda)/2}$ \citep{Derouich2003a}. All collisional rates are thus proportional to $n_{\rm H}$.

Elastic collisions conserve the population of a level, so $\mathcal{D}^{(0)}(J,T)\equiv0$ \citep{Derouich2020}, while for $k>0$ they relax the polarization at the rate $\mathcal{D}^{(k)}(J,T)$. For the Na\,{\sc i} $3p\,{}^2P_{3/2}$ and $3p\,{}^2P_{1/2}$ levels, Eq.~\eqref{eq:coll_general} with $k=q=0$ becomes
\begin{equation}
\begin{aligned}
\left.\frac{d\rho^0_0(P_{3/2})}{dt}\right|_{\rm coll}
={}&-\frac{1}{\sqrt2}D^{(0)}(3/2\!\to\!1/2,T)\rho^0_0(P_{3/2})
+D^{(0)}(1/2\!\to\!3/2,T)\rho^0_0(P_{1/2}),\\
\left.\frac{d\rho^0_0(P_{1/2})}{dt}\right|_{\rm coll}
={}&-\sqrt2 D^{(0)}(1/2\!\to\!3/2,T)\rho^0_0(P_{1/2})
+D^{(0)}(3/2\!\to\!1/2,T)\rho^0_0(P_{3/2}).
\end{aligned}
\label{eq:na_rankzero_coll}
\end{equation}
The square-root factors follow directly from Eq.~\eqref{eq:Rk_def}. The weighted sum of the two collisional equations conserves the total population of the fine-structure term, as required.

The upper level of Sr\,{\sc i} 4607~\AA, $5s5p\,{}^1P_1$, has $S=0$ and no fine-structure partner. There is no population transfer, $\mathcal{R}^{(0)}=0$, and the alignment is relaxed only by depolarization:
\begin{equation}
\left.\frac{d\rho^2_q(\mathrm{Sr})}{dt}\right|_{\rm coll} = -\mathcal{D}^{(2)}_u\,\rho^2_q(\mathrm{Sr}), \qquad \text{with} \quad \mathcal{D}^{(2)}_u \equiv \mathcal{D}^{(2)}(1, T).
\label{eq:coll_sr}
\end{equation}

The upper level of Na\,{\sc i} D$_2$, $3p\,{}^2P_{3/2}$, forms a fine-structure doublet with $3p\,{}^2P_{1/2}$, and collisions with hydrogen transfer population between the two levels. Two consequences follow for the D$_2$ alignment.
\begin{enumerate}
    \item Population transfer out of $J=3/2$ into $J'=1/2$ adds to the total relaxation rate of the alignment (Eq.~\eqref{eq:Rk_def}) the term $D^{(0)}(3/2\rightarrow1/2,T)/\sqrt2$. With the detailed balance relation (Eq.~\eqref{eq:detailed_balance_Dk}) it is expressed through the rate $D^{(0)}(1/2\rightarrow3/2,T)$ tabulated by \citet{Derouich2020} (see also \citealt{Derouich2012}), as written in Eq.~\eqref{eq:coll_na}; the fine-structure splitting is $\Delta E/(hc)\simeq17.2$~cm$^{-1}$, so that $\exp(\Delta E/k_BT)\simeq1.004$--1.005 at 5000--6000~K.
    \item The $J'=1/2$ level cannot carry alignment ($k \le 2J' = 1$), so no alignment is transferred into $J=3/2$: $D^{(2)}(1/2 \rightarrow 3/2, T) \equiv 0$.
\end{enumerate}
From Eq.~\eqref{eq:Rk_def}, the total collisional relaxation rate of the D$_2$ upper-level alignment is therefore
\begin{equation}
\mathcal{R}^{(2)}_u = \mathcal{D}^{(2)}_u + \frac{1}{\sqrt{2}}\;D^{(0)}(3/2 \rightarrow 1/2, T) = \mathcal{D}^{(2)}_u + \frac{\exp(\Delta E/k_BT)}{2\sqrt{2}}\;D^{(0)}(1/2 \rightarrow 3/2, T),
\label{eq:coll_na}
\end{equation}
where $\mathcal{D}^{(2)}_u \equiv \mathcal{D}^{(2)}(3/2, T)$. The alignment of the upper level is thus relaxed by collisions at the rate $\mathcal{D}^{(2)}_u$ for Sr\,{\sc i} and at the rate $\mathcal{R}^{(2)}_u$ for Na\,{\sc i} D$_2$.

\subsection{Magnetic-Field Term and the Hanle Parameter}\label{subsec:magnetic}

A magnetic field $\bm{B}$ makes the atomic angular momentum precess about the field direction  at the Larmor angular frequency $\omega_L=8.794\times10^{6}\,B$~rad\,s$^{-1}$, where  $B$ is the field strength in gauss.
Let $\theta_B \in [0,\pi]$ and $\chi_B \in [0,2\pi)$ be the inclination and azimuth of the field with respect to the local vertical. In the linear Zeeman regime the magnetic Hamiltonian is $H_B = g_J\,\mu_B\,\bm{B}\cdot\bm{J}$, where $\mu_B$ is the Bohr magneton, $\bm{J}$ is the dimensionless angular momentum operator and $g_J$ is the Land\'e factor of the level \citep[e.g.,][]{Landi2004}.
The Hamiltonian $H_B$ contributes  to the evolution of the density matrix; the resulting magnetic term of the statistical equilibrium equations in the vertical frame \citep{Blum1996, Landi2004} has the following properties:
 (i) For $k=0$, the field does not change the population. (ii) For a vertical field ($\theta_B=0$) the term reduces to $-i\,q\,g_J\,\omega_L\,\rho^k_q$: each coherence precesses at the angular frequency $q\,g_J\,\omega_L$. (iii) An inclined field couples components of the same rank with $\Delta q=\pm1$.

Hanle depolarization results from the competition between precession and the total relaxation of the upper-level alignment. It is measured by the Hanle parameter
\begin{equation}
\Gamma = g_u\,\mathcal{X},
\label{eq:Gamma_def}
\end{equation}
where $g_u$ is the Land\'e factor of the upper level ($g_u = 1$ for Sr\,{\sc i} 4607~\AA\ and $g_u = 4/3$ for Na\,{\sc i} D$_2$) and $\mathcal{X}$ is the reduced magnetic field,
\begin{equation}
\mathcal{X}_{\rm Sr} = \frac{\omega_L}{A_{u\ell} + \mathcal{D}^{(2)}_u},
\qquad
\mathcal{X}_{\rm Na} = \frac{\omega_L}{A_{u\ell} + \mathcal{R}^{(2)}_u},
\label{eq:X_lines}
\end{equation}
with $A_{u\ell}$ the Einstein coefficient for spontaneous emission. The denominators are the total relaxation rates of the upper-level alignment derived in Sect.~\ref{subsec:coll}: radiative decay plus depolarization for Sr\,{\sc i}, and radiative decay plus depolarization and population transfer for Na\,{\sc i} D$_2$ \citep{Derouich2003a, Derouich2020, Qutub2025}.

\subsection{Application to the Na\,{\sc i} D$_1$--D$_2$ and Sr\,{\sc i} 4607~\AA\ Models}\label{subsec:atomic_models}

Both diagnostics are resonance transitions from the atomic ground level, with a three-level Na\,{\sc i} model ($3s\,{}^2S_{1/2}$, $3p\,{}^2P_{1/2}$, $3p\,{}^2P_{3/2}$) and a two-level Sr\,{\sc i} model. Both Na\,{\sc i} D$_1$ and D$_2$ are radiatively pumped and their upper populations obey the coupled rank-zero SEEs of Eq.~\eqref{eq:na_rankzero_coll}. Hyperfine structure is neglected. Within this model, each line is characterized by its angular momenta $J_\ell$ and $J_u$, the Land\'e factor $g_u$ and the polarizability factor $w^{(2)}_{J_uJ_\ell}$ of the upper level, the Einstein coefficient $A_{u\ell}$, and the collisional rates of Sect.~\ref{subsec:coll}.

The ground levels, $3s\,{}^2S_{1/2}$ of Na\,{\sc i} and $5s^2\,{}^1S_0$ of Sr\,{\sc i}, have $J_\ell=1/2$ and $J_\ell=0$. Since $k \le 2J_\ell \le 1$, neither can carry alignment, and the orientation allowed for $J_\ell=1/2$ is not excited by unpolarized radiation. Both lower levels are therefore unpolarized; only the upper levels are aligned, and the depolarization of the lower levels plays no role.
 The transition $3s\,{}^2S_{1/2}\rightarrow 3p\,{}^2P_{3/2}$ has an upper level with $S=1/2$, four magnetic sublevels, and $g_u = 4/3$. Its alignment is relaxed collisionally at the rate $\mathcal{R}^{(2)}_u$ of Eq.~\eqref{eq:coll_na}, which includes the population exchange with $3p\,{}^2P_{1/2}$. The polarizability factor is $w^{(2)}_{3/2,1/2} = 1/\sqrt{2} \simeq 0.707$.
The singlet transition $5s^2\,{}^1S_0\rightarrow 5s5p\,{}^1P_1$ has $J_\ell=0$, $J_u=1$, and $g_u=1$. It is the standard $0\rightarrow1$ case of resonance scattering polarization. With no fine-structure partner, its alignment is relaxed collisionally only at the depolarization rate $\mathcal{D}^{(2)}_u$ of Eq.~\eqref{eq:coll_sr}. Its polarizability factor takes the largest possible value, $w^{(2)}_{1,0}=1$.
For the same anisotropy, and without collisions or magnetic fields, the Sr\,{\sc i} upper level therefore acquires the larger alignment, while the larger Land\'e factor of the Na\,{\sc i} upper level makes its coherences precess faster in a given field (Eqs.~\eqref{eq:Gamma_def} and \eqref{eq:X_lines}).

\section{Analytical Solutions of the Statistical Equilibrium Equations and the Microturbulent Hanle Effect}\label{sec:solution}

\subsection{Population and Alignment in the Absence of a Magnetic Field}\label{subsec:zerofield}

For the unpolarized ground levels of Sect.~\ref{subsec:atomic_models}, the absorption term feeds only $\rho^0_0(\alpha_u J_u)$ and $\rho^2_0(\alpha_u J_u)$, at rates  proportional to $\sqrt{(2J_\ell+1)/(2J_u+1)}\,w^{(k)}_{J_uJ_\ell}B_{\ell u}\mathcal J^k_0(\nu)\rho^0_0(\alpha_\ell J_\ell)$, $k=0,2$ \citep{Landi2004}.
The magnetic term never enters the rank-zero equations (Sect.~\ref{subsec:magnetic}); we first take $B=0$, which for the alignment is equivalent to a vertical field ($\theta_B=0$). For Na\,{\sc i}, the $3p\,{}^2P_{3/2}$ and $3p\,{}^2P_{1/2}$ populations are coupled by the collisional terms of Eq.~\eqref{eq:na_rankzero_coll}. Retaining radiative pumping through D$_2$ and D$_1$, respectively, the steady-state equations are
\begin{equation}
\begin{aligned}
\frac{d\rho^0_0(P_{3/2})}{dt}=0={}&
\frac{B_{\ell u}\mathcal J^0_0(\nu_{\rm D_2})\rho^0_0(S_{1/2})}{\sqrt2}
-A_{u\ell}\rho^0_0(P_{3/2})\\
&-\frac{D^{(0)}(3/2\!\to\!1/2,T)}{\sqrt2}\rho^0_0(P_{3/2})
+D^{(0)}(1/2\!\to\!3/2,T)\rho^0_0(P_{1/2}),\\[2pt]
\frac{d\rho^0_0(P_{1/2})}{dt}=0={}&
B_{\ell,1/2}\mathcal J^0_0(\nu_{\rm D_1})\rho^0_0(S_{1/2})
-A_{1/2,\ell}\rho^0_0(P_{1/2})\\
&-\sqrt2 D^{(0)}(1/2\!\to\!3/2,T)\rho^0_0(P_{1/2})
+D^{(0)}(3/2\!\to\!1/2,T)\rho^0_0(P_{3/2}).
\end{aligned}
\label{eq:na_population_see}
\end{equation}
Here $A_{u\ell}$ and $B_{\ell u}$ are the D$_2$ Einstein coefficients already used above, while $A_{1/2,\ell}$ and $B_{\ell,1/2}$ are the corresponding coefficients for D$_1$. Eliminating $\rho^0_0(P_{1/2})$ gives the analytical solution
\begin{equation}
\begin{aligned}
\rho^0_0(P_{3/2})={}&\rho^0_0(S_{1/2})\;\times\\[-2pt]
&\frac{\displaystyle
 \frac{B_{\ell u}\mathcal J^0_0(\nu_{\rm D_2})}{\sqrt2}
 +\frac{D^{(0)}(1/2\!\to\!3/2,T)\, B_{\ell,1/2}\mathcal J^0_0(\nu_{\rm D_1})}
 {A_{1/2,\ell}+\sqrt2D^{(0)}(1/2\!\to\!3/2,T)}}
 {\displaystyle A_{u\ell}
 +\frac{A_{1/2,\ell}D^{(0)}(3/2\!\to\!1/2,T)}
 {\sqrt2\,[A_{1/2,\ell}+\sqrt2 D^{(0)}(1/2\!\to\!3/2,T)]}}.
\end{aligned}
\label{eq:na_population_solution}
\end{equation}
The D$_1$ upper-level population then follows from the second equation,
\begin{equation}
\rho^0_0(P_{1/2})=\frac{B_{\ell,1/2}\mathcal J^0_0(\nu_{\rm D_1})\rho^0_0(S_{1/2})
 +D^{(0)}(3/2\!\to\!1/2,T)\rho^0_0(P_{3/2})}
 {A_{1/2,\ell}+\sqrt2 D^{(0)}(1/2\!\to\!3/2,T)}.
\label{eq:na_population_D1}
\end{equation}
In the absence of fine-structure transfer, the two expressions reduce to the independent radiative population balances for D$_1$ and D$_2$. The common ground-level population cancels from the fractional alignment. It is convenient to write the effect of the coupling as a population factor,
\begin{equation}
\Pi_{\rm Na}\equiv\frac{\rho^0_0(P_{3/2})}{\rho^0_0(P_{3/2})\big|_{D^{(0)}=0}}
=\frac{\sqrt2\,A_{u\ell}\,\rho^0_0(P_{3/2})}{B_{\ell u}\mathcal J^0_0(\nu_{\rm D_2})\,\rho^0_0(S_{1/2})},
\label{eq:pop_factor}
\end{equation}
which equals unity without population transfer and, through Eq.~\eqref{eq:na_population_solution}, depends on $n_{\rm H}$, $T$, and the ratio $\mathcal J^0_0(\nu_{\rm D_1})/\mathcal J^0_0(\nu_{\rm D_2})$.

For Sr\,{\sc i} 4607~\AA, which has no fine-structure partner, the population is
\begin{equation}
\rho^0_0(P_1)=\frac{B_{\ell u}\,\mathcal J^0_0(\nu_{\rm Sr})\,\rho^0_0(S_0)}{\sqrt3\,A_{u\ell}}.
\label{eq:pop_sr}
\end{equation}
The alignment of the upper level is driven only by anisotropic pumping in D$_2$ (or in the Sr\,{\sc i} line). Because a $J=1/2$ level carries no alignment, the D$_1$ upper level provides no collisional source of rank-two polarization. For $B=0$:
\begin{equation}
\rho^2_0(P_{3/2})\big|_{B=0} = \frac{B_{\ell u}\,\mathcal{J}^2_0(\nu_{\rm D_2})\,\rho^0_0(S_{1/2})}{2\left(A_{u\ell}+\mathcal{R}^{(2)}_u\right)}, \qquad
\rho^2_0(P_1)\big|_{B=0} = \frac{B_{\ell u}\,\mathcal{J}^2_0(\nu_{\rm Sr})\,\rho^0_0(S_0)}{\sqrt{3}\left(A_{u\ell}+\mathcal{D}^{(2)}_u\right)}.
\label{eq:ali}
\end{equation}
In particular, population coupling changes the denominator of the fractional D$_2$ alignment through $\rho^0_0(P_{3/2})$ but does not modify the rank-two relaxation operator itself.

\subsection{Inclined Magnetic Field}\label{subsec:inclined}

A field inclined to the vertical ($\theta_B\neq0$) breaks the cylindrical symmetry. Coherences with $q\neq0$ then appear, and the five components $\rho^2_q$ ($q=-2,\dots,2$) of the upper-level alignment are coupled by the precession. Since the magnetic term vanishes for $k=0$, the population is not affected by the field and is given by Eqs.~\eqref{eq:na_population_solution} and \eqref{eq:na_population_D1} for the two Na\,{\sc i} upper levels and by Eq.~\eqref{eq:pop_sr} for Sr\,{\sc i}. For $k=2$, these components obey a tridiagonal system of linear equations, in which the total relaxation rate of the upper-level alignment is $A_{u\ell}+\gamma^{(2)}_u$, with $\gamma^{(2)}_u \equiv \mathcal{R}^{(2)}_u$ for Na\,{\sc i} D$_2$ and $\gamma^{(2)}_u \equiv \mathcal{D}^{(2)}_u$ for Sr\,{\sc i} 4607~\AA. Its solution for a field of inclination $\theta_B$ is \citep[e.g.,][]{Stenflo1994, Landi2004}
\begin{equation}
\frac{\rho^2_0(\theta_B)}{\rho^2_0|_{B=0}} =
\left(\frac{3\cos^2\theta_B-1}{2}\right)^{2}
+\frac{3\sin^2\theta_B\cos^2\theta_B}{1+\Gamma^2}
+\frac{\frac{3}{4}\sin^4\theta_B}{1+4\Gamma^2},
\label{eq:rho20_theta}
\end{equation}
where $\Gamma = g_u\,\mathcal{X}$ is evaluated with the reduced field of Eq.~\eqref{eq:X_lines} ($g_u = 4/3$ and $\mathcal{X}_{\rm Na}$ for Na\,{\sc i} D$_2$; $g_u = 1$ and $\mathcal{X}_{\rm Sr}$ for Sr\,{\sc i} 4607~\AA).

The three terms of Eq.~\eqref{eq:rho20_theta} are the contributions of the alignment components $Q_B = 0$, $\pm1$, $\pm2$ defined with respect to the field direction, projected onto the vertical. The $Q_B = 0$ component does not precess; the $|Q_B| = 1$ and 2 coherences are reduced by the Lorentzian factors $(1 + Q_B^2\Gamma^2)^{-1}$. For $\Gamma \rightarrow 0$ the geometric weights add up to unity and $\rho^2_0 = \rho^2_0|_{B=0}$; for $\Gamma \gg 1$ (Hanle saturation) only the first term remains.

\subsection{Isotropic Microturbulent Magnetic-Field Average}\label{subsec:microturb}

For a microturbulent field of fixed strength $B$ and isotropically distributed directions, averaging Eq.~\eqref{eq:rho20_theta} over $\theta_B$ and $\chi_B$ removes the coherences with $q\neq0$; with the angular averages 1/5, 2/5, and 2/5 of the three geometric weights, it gives $\bar\rho^2_0(\alpha_uJ_u)=\rho^2_0(\alpha_uJ_u)|_{B=0}\,\mathcal H(\Gamma)$ for both lines, where the microturbulent Hanle depolarization factor is \citep{Stenflo1982, Landi2004}
\begin{equation}
\mathcal{H}(\Gamma) = \frac{1}{5}\left[1+\frac{2}{1+\Gamma^2}+\frac{2}{1+4\,\Gamma^2}\right].
\label{eq:Hgeneral}
\end{equation}

$\mathcal{H}$ decreases monotonically from 1 at $\Gamma=0$ to $1/5$ for $\Gamma\gg1$. The saturation value $1/5$ follows from the isotropy of the field distribution alone; it does not depend on the transition or on the field strength, which makes it a convenient check for numerical solvers. At $\Gamma = 1$, $\mathcal{H} = 12/25 = 0.48$. The decrease of $\mathcal{H}$ with $\ln B$ is steepest at $\Gamma = 1/\sqrt{2}$, where $\mathcal{H} = 3/5$, half-way between the two limits.

\section{Fractional Alignment, Emergent $Q/I$, and Critical Fields}\label{sec:qi}

\subsection{Fractional Atomic Alignment}\label{subsec:alignment}

The fractional alignment of the upper level \citep{Landi2004},
\begin{equation}
\sigma^2_0(J_u)\equiv\frac{\bar\rho^2_0(\alpha_u J_u)}{\rho^0_0(\alpha_u J_u)},
\label{eq:sigma_def}
\end{equation}
separates the polarization from the overall excitation of the level. Using the coupled population of Eq.~\eqref{eq:na_population_solution} for Na\,{\sc i} D$_2$, and Eq.~\eqref{eq:pop_sr} for Sr\,{\sc i}, together with the rank-two solutions of Eq.~\eqref{eq:ali}, we obtain
\begin{align}
\sigma^2_0(P_{3/2})={}&\frac{B_{\ell u}\mathcal{J}^2_0(\nu_{\rm D_2})\,\rho^0_0(S_{1/2})}
 {2(A_{u\ell}+\mathcal R_u^{(2)})\,\rho^0_0(P_{3/2})}\,\mathcal H_{\rm Na}
 =\frac{1}{\sqrt2}\,\frac{A_{u\ell}}{A_{u\ell}+\mathcal R_u^{(2)}}\,\frac{1}{\Pi_{\rm Na}}\,\frac{\mathcal J^2_0(\nu_{\rm D_2})}{\mathcal J^0_0(\nu_{\rm D_2})}\,\mathcal H_{\rm Na},\label{eq:sigma_lines}\\
\sigma^2_0(P_1)={}&\frac{A_{u\ell}}{A_{u\ell}+\mathcal D_u^{(2)}}
\frac{\mathcal J^2_0(\nu_{\rm Sr})}{\mathcal J^0_0(\nu_{\rm Sr})}\,\mathcal H_{\rm Sr}.\label{eq:sigma_sr}
\end{align}
The second form of Eq.~\eqref{eq:sigma_lines} follows from Eq.~\eqref{eq:pop_factor}. The line-specific Hanle factors are
\begin{equation}
\mathcal H_{\rm Na}=\frac{1}{5}\left[1+\frac{2}{1+\frac{16}{9}\mathcal X_{\rm Na}^2}
+\frac{2}{1+\frac{64}{9}\mathcal X_{\rm Na}^2}\right],\quad
\mathcal H_{\rm Sr}=\frac{1}{5}\left[1+\frac{2}{1+\mathcal X_{\rm Sr}^2}
+\frac{2}{1+4\mathcal X_{\rm Sr}^2}\right],
\label{eq:HanleFactors}
\end{equation}
where the coefficients $16/9$ and $64/9$ come from $g_u=4/3$. Apart from $w^{(2)}_{J_uJ_\ell}$ and the anisotropy $\mathcal J^2_0/\mathcal J^0_0$, the fractional alignment is thus the product of the collisional factor $A_{u\ell}/(A_{u\ell}+\gamma^{(2)}_u)$, the population factor $1/\Pi_{\rm Na}$ (for Na\,{\sc i} only), and the Hanle factor $\mathcal{H}$. Without collisions and magnetic fields both expressions reduce to the standard result $\sigma^2_0(J_u)=w^{(2)}_{J_uJ_\ell}\,\mathcal J^2_0/\mathcal J^0_0$ \citep{Landi2004}.

\subsection{Approximate Line-Center Fractional Linear Polarization}\label{subsec:qi}

At line center, and within the adopted optically simplified treatment, the emergent $Q/I$ can be estimated locally from the emission coefficients of the aligned upper level \citep{Landi2004}. Neglecting continuum polarization, dichroism and lower-level polarization, and taking the positive Stokes $Q$ direction parallel to the nearest solar limb, the emission coefficients for a line of sight with $\mu=\cos\theta$ are proportional to
\begin{equation}
\varepsilon_I\propto1+\frac{1}{2\sqrt2}\left(3\mu^2-1\right)w^{(2)}_{J_uJ_\ell}\,\sigma^2_0(J_u),\qquad
\varepsilon_Q\propto\frac{3}{2\sqrt2}\left(1-\mu^2\right)w^{(2)}_{J_uJ_\ell}\,\sigma^2_0(J_u),
\label{eq:emissivities}
\end{equation}
with the same proportionality constant. Their ratio for $\mu \rightarrow 0$ is
\begin{equation}
\left(\frac{Q}{I}\right)_{\mu \to 0} \simeq
\frac{\frac{3}{2\sqrt{2}}\,w^{(2)}_{J_uJ_\ell}\,\sigma^2_0(J_u)}
{1-\frac{1}{2\sqrt{2}}\,w^{(2)}_{J_uJ_\ell}\,\sigma^2_0(J_u)}.
\label{eq:QI_general}
\end{equation}
In the quiet photosphere $\sigma^2_0 \ll 1$, so the denominator is close to unity. In this weak-polarization limit, Eqs.~\eqref{eq:sigma_lines} and \eqref{eq:sigma_sr} give
\begin{align}
\left(\frac{Q}{I}\right)_{\mu \to 0}^{\rm Na} &\simeq
\frac{3}{8}\frac{B_{\ell u}\mathcal J^2_0(\nu_{\rm D_2})\rho^0_0(S_{1/2})}
{(A_{u\ell}+\mathcal R_u^{(2)})\rho^0_0(P_{3/2})}\,\mathcal H_{\rm Na}
=\frac{3}{4\sqrt2}\,\frac{A_{u\ell}}{A_{u\ell}+\mathcal R_u^{(2)}}\,\frac{1}{\Pi_{\rm Na}}\,\frac{\mathcal J^2_0(\nu_{\rm D_2})}{\mathcal J^0_0(\nu_{\rm D_2})}\,\mathcal H_{\rm Na},\label{eq:QI_weak_Na}\\
\left(\frac{Q}{I}\right)_{\mu \to 0}^{\rm Sr} &\simeq \frac{3}{2\sqrt{2}}\,
\frac{A_{u\ell}}{A_{u\ell}+\mathcal{D}^{(2)}_u}\,\mathcal{H}_{\rm Sr}\,\frac{\mathcal{J}^2_0(\nu_{\rm Sr})}{\mathcal{J}^0_0(\nu_{\rm Sr})}. \label{eq:QI_weak_Sr}
\end{align}
Without collisions and magnetic fields, $(Q/I)_{\mu\to0}\simeq\frac{3}{2\sqrt2}\,(w^{(2)}_{J_uJ_\ell})^2\,\mathcal J^2_0/\mathcal J^0_0$,
so that, for the same anisotropy, Sr\,{\sc i} 4607~\AA\ ($w^{(2)}_{1,0} = 1$) gives twice the $Q/I$ of Na\,{\sc i} D$_2$ ($w^{(2)}_{3/2,1/2} = 1/\sqrt{2}$).

\subsection{Critical Hanle Fields}\label{subsec:Bc}

The critical Hanle field $B_c$ is defined by $\Gamma = 1$, where $\mathcal{H} = 12/25 = 0.48$ (Sect.~\ref{subsec:microturb}), i.e., by
\begin{equation}
g_u\,\omega_L = A_{u\ell} + \gamma^{(2)}_u.
\label{eq:Bc_condition}
\end{equation}
With $\omega_L=8.794\times10^{6}\,B$~rad\,s$^{-1}$,
\begin{equation}
B_c(\mathrm{Na}) = \frac{A_{u\ell}+\mathcal{R}_u^{(2)}}{8.794\times10^6\,g_u}\quad [\mathrm{G}],
\qquad
B_c(\mathrm{Sr}) = \frac{A_{u\ell}+\mathcal{D}_u^{(2)}}{8.794\times10^6\,g_u}\quad [\mathrm{G}],
\label{eq:Bc}
\end{equation}
with $A_{u\ell}$, $\mathcal{R}^{(2)}_u$, and $\mathcal{D}^{(2)}_u$ in $\mathrm{s}^{-1}$. Collisions shorten the lifetime of the alignment, and the Hanle-sensitive range moves to stronger fields.

\section{Results and Discussion}\label{sec:results}

\subsection{Adopted Parameters}\label{subsec:params}

Table~\ref{tab:params} lists the atomic and collisional parameters used below. The Einstein coefficients $A_{u\ell}$ are taken from the NIST compilation \citep{Sansonetti2005}. The collisional rates are those of the semi-classical theory of \citet{Derouich2003a} for $p$ ($l=1$) levels of neutral atoms and the variation laws of \citet{Derouich2012} and \citet{Derouich2020}; they enter the statistical equilibrium equations as in Sect.~\ref{subsec:coll}.

For $p$ levels the rates depend on the effective principal quantum number of the level, $n^* = [2(E_\infty - E_{\rm level})]^{-1/2}$ (with the energy difference expressed in Hartree atomic units), which is $n^* \simeq 2.117$ for Na\,{\sc i} $3p\,{}^2\mathrm{P}_{3/2}$ and $n^* \simeq 2.128$ for Sr\,{\sc i} $5s5p\,{}^1\mathrm{P}_1$ \citep{Derouich2003a, Derouich2020}. The velocity exponents of the cross sections ($\sigma\propto v^{-\lambda}$) are $\lambda = 0.234$ for Na\,{\sc i} and $\lambda = 0.236$ for Sr\,{\sc i} (Table~3 of \citealt{Derouich2003a}), which gives the temperature scaling $\mathcal{D}^{(2)}_u\propto T^{(1-\lambda)/2}$ of the depolarization rates (Sect.~\ref{subsec:coll}).

Concerning the \emph{Sr\,{\sc i} 4607~\AA}, interpolating the results of \citet{Derouich2003a} to $n^* = 2.128$ gives the depolarization rate coefficient $\mathcal{D}^{(2)}_u / n_{\rm H} = 1.350 \times 10^{-8}\ \mathrm{cm^3\,s^{-1}}$ at $T_0 = 5000$~K. Scaling to $T = 5800$~K with the factor $(5800/5000)^{(1-0.236)/2} \simeq 1.0583$ and taking $n_{\rm H} = 10^{16}\ \mathrm{cm}^{-3}$ gives $\gamma^{(2)}_u(\mathrm{Sr}) = \mathcal{D}^{(2)}_u = 14.28 \times 10^7\ \mathrm{s}^{-1}$.
For the \emph{Na\,{\sc i} D$_2$}, the total relaxation rate of the alignment is $\gamma^{(2)}_u = \mathcal{R}^{(2)}_u$ (Eq.~\eqref{eq:coll_na}). Its two parts at $T_0 = 5000$~K are:
\begin{enumerate}
    \item \emph{Depolarization rate $\mathcal{D}^{(2)}_u$.} The variation law of \citet[][Table~1]{Derouich2020} for $J=3/2$ ($k=2$) gives $\mathcal{D}^{(2)}_u / n_{\rm H} = 10^{-10} \times 12.229 \times (n^*)^{2.7517} = 0.963 \times 10^{-8}\ \mathrm{cm^3\,s^{-1}}$ at $n^* = 2.117$, close to the value $0.952 \times 10^{-8}\ \mathrm{cm^3\,s^{-1}}$ interpolated from \citet{Derouich2003a}, which we adopt.
    \item \emph{Population transfer rate.} The variation law of \citet[][Table~1]{Derouich2020} for $k=0$ gives $D^{(0)}(1/2 \rightarrow 3/2) / n_{\rm H} = 10^{-10} \times 9.75 \times (n^*)^{2.7054} = 0.742 \times 10^{-8}\ \mathrm{cm^3\,s^{-1}}$ at $n^* = 2.117$. The formula of \citet{Derouich2012}, $D^{(0)}(1/2 \rightarrow 3/2)/n_{\rm H} = 0.975 \times 10^{-9}\,(n^*)^{2.705}\,(T/5000\,{\rm K})^{0.400}$, gives $0.741 \times 10^{-8}\ \mathrm{cm^3\,s^{-1}}$ at $n^* = 2.117$ and $T=5000$~K, within 0.2\% of the 2020 law. Detailed balance (Eq.~\eqref{eq:detailed_balance_Dk}) gives $D^{(0)}(3/2 \rightarrow 1/2) = \frac{1}{2}\,\exp(\Delta E / k_B T)\,D^{(0)}(1/2 \rightarrow 3/2)$, with $\exp(\Delta E/k_BT)=1.005$ at 5000~K, and multiplication by $1/\sqrt{2}$ (Eq.~\eqref{eq:coll_na}) gives the contribution of population transfer to $\mathcal{R}^{(2)}_u$: $(1/\sqrt{2})\,D^{(0)}(3/2 \rightarrow 1/2) / n_{\rm H} = 0.264 \times 10^{-8}\ \mathrm{cm^3\,s^{-1}}$.
\end{enumerate}
The sum is $\mathcal{R}^{(2)}_u / n_{\rm H} = (0.952 + 0.264) \times 10^{-8} = 1.216 \times 10^{-8}\ \mathrm{cm^3\,s^{-1}}$ at 5000~K ($1.227 \times 10^{-8}\ \mathrm{cm^3\,s^{-1}}$ with the 2020 law for $\mathcal{D}^{(2)}_u$). At $T=5800$~K the depolarization rate is scaled by $(5800/5000)^{(1-0.234)/2} \simeq 1.0585$ and the population transfer rate by $(5800/5000)^{0.400}\simeq1.0612$ \citep{Derouich2012}, with $\exp(\Delta E/k_BT)=1.004$. At $n_{\rm H} = 10^{16}\ \mathrm{cm}^{-3}$ the two parts are $10.08\times10^7$ and $2.80\times10^7\ \mathrm{s}^{-1}$, so that $\gamma^{(2)}_u(\mathrm{Na}) = \mathcal{R}^{(2)}_u = 12.87 \times 10^7\ \mathrm{s}^{-1}$.

The density $n_{\rm H}=10^{16}\ \mathrm{cm}^{-3}$ is representative of the layers where the Sr\,{\sc i} 4607~\AA\ line forms. The cores of the Na\,{\sc i} D lines form higher, in the upper photosphere and lower chromosphere \citep[e.g.,][]{Leenaarts2010}, where $n_{\rm H}\sim10^{14}$--$10^{15}\ \mathrm{cm}^{-3}$; for Na\,{\sc i} we use $n_{\rm H}=10^{16}\ \mathrm{cm}^{-3}$ only as a common reference, and the dependence on $n_{\rm H}$ is given in Sect.~\ref{subsec:collfactor}.

For the population calculation, we use $A_{u\ell}=6.16\times10^7\,\mathrm{s}^{-1}$ for D$_2$ and $A_{1/2,\ell}=6.14\times10^7\,\mathrm{s}^{-1}$ for D$_1$, with wavelengths $\lambda_{\rm D_2}=5889.950$~\AA\ and $\lambda_{\rm D_1}=5895.924$~\AA\ \citep{Sansonetti2005, NISTNaI}. The Einstein relations give
\begin{equation}
\frac{B_{\ell,1/2}}{B_{\ell u}}=
\frac{A_{1/2,\ell}}{2A_{u\ell}}
\left(\frac{\nu_{\rm D_2}}{\nu_{\rm D_1}}\right)^3\simeq 0.4999.
\label{eq:Einstein_pumping_ratio}
\end{equation}
In the numerical examples we assume equal mean intensities at the two D lines, $\mathcal J^0_0(\nu_{\rm D_1})=\mathcal J^0_0(\nu_{\rm D_2})$. The D$_1$ pumping is then 0.707 times the D$_2$ pumping in the population equations~\eqref{eq:na_population_see}. This is a reference choice, not a claim that the solar D-line radiation fields are equal. At $T=5800$~K and $n_{\rm H}=10^{16}\,\mathrm{cm}^{-3}$ the population transfer rates are $D^{(0)}(1/2\to3/2)=7.87\times10^7\,\mathrm{s}^{-1}$ and $D^{(0)}(3/2\to1/2)=3.95\times10^7\,\mathrm{s}^{-1}$, and Eq.~\eqref{eq:pop_factor} gives $\Pi_{\rm Na}=1.139$. The effective Na\,{\sc i} fractional-alignment factor, $[A_{u\ell}/(A_{u\ell}+\mathcal R^{(2)}_u)]/\Pi_{\rm Na}$, is therefore 0.284 instead of the collisional factor 0.324 alone, and the zero-field $Q/I$ coefficient is 0.151 instead of 0.172 per unit anisotropy. For $\mathcal J^0_0(\nu_{\rm D_1})/\mathcal J^0_0(\nu_{\rm D_2})=0.5$ or 2.0 this coefficient becomes 0.172 or 0.121. These numbers are illustrative; Eqs.~\eqref{eq:na_population_see}--\eqref{eq:na_population_D1} keep the two radiation fields separate.

The normalized Hanle factors and the critical fields do not depend on the absolute values of $\mathcal{J}^0_0$ and $\mathcal{J}^2_0$. The Na\,{\sc i} population factor depends on the D$_1$/D$_2$ pumping ratio, which we have therefore specified explicitly. For a fixed pumping ratio, the alignment and $Q/I$ scale linearly with $\mathcal{J}^2_0/\mathcal{J}^0_0$ (Eqs.~\eqref{eq:sigma_lines}, \eqref{eq:QI_weak_Na}, and \eqref{eq:QI_weak_Sr}); quoting them per unit anisotropy isolates the atomic and collisional differences between the two lines. Realistic modeling must also include the wavelength dependence of the radiation field, the formation heights, partial frequency redistribution, and multidimensional transfer. Here both Na\,{\sc i} fine-structure populations are solved self-consistently within the three-level, optically simplified model, but the result remains an illustrative model estimate rather than a full non-LTE polarized-transfer prediction.

\begin{table}[ht]
\bc
\caption{Atomic and collisional parameters adopted for Na\,{\sc i} D$_2$ and Sr\,{\sc i} 4607\,\AA. $A_{u\ell}$ is from \citet{Sansonetti2005}; the 5000~K rate coefficients and velocity exponents $\lambda$ are from \citet{Derouich2003a}, \citet{Derouich2012}, and \citet{Derouich2020}, combined as in Eq.~\eqref{eq:coll_na}; the total collisional relaxation rate of the upper-level alignment $\gamma^{(2)}_u$ ($\mathcal{R}^{(2)}_u$ for Na\,{\sc i} D$_2$, $\mathcal{D}^{(2)}_u$ for Sr\,{\sc i} 4607~\AA) is evaluated at $n_{\rm H}=10^{16}\ \mathrm{cm}^{-3}$ and $T=5800$~K. For Na\,{\sc i}, $\lambda$ refers to the depolarization rate; the population transfer rate is scaled with $(T/5000\,{\rm K})^{0.400}$.}
\label{tab:params}
\begin{tabular}{lcccccccc}
\hline
Line & $\lambda_0$ & $J_\ell\rightarrow J_u$ & $w^{(2)}_{J_uJ_\ell}$ & $g_u$ & $A_{u\ell}$ & Rate coeff. (5000~K) & $\lambda$ & $\gamma^{(2)}_u$ \\
 & (\AA) & & & & ($10^7\,\mathrm{s}^{-1}$) & ($10^{-8}\,\mathrm{cm^3\,s^{-1}}$) & & ($10^7\,\mathrm{s}^{-1}$) \\
\hline
Na\,{\sc i} D$_2$ & 5890 & $1/2\rightarrow3/2$ & 0.707 & 4/3 & 6.16 & 1.216 & 0.234 & 12.87 \\
Sr\,{\sc i}        & 4607 & $0\rightarrow1$       & 1.000 & 1   & 20.1 & 1.350 & 0.236 & 14.28 \\
\hline
\end{tabular}
\ec
\end{table}

Table~\ref{tab:derived} collects the quantities obtained from these parameters with Eqs.~\eqref{eq:sigma_lines}, \eqref{eq:QI_weak_Na}, \eqref{eq:QI_weak_Sr}, and \eqref{eq:Bc}.

\begin{table}[ht]
\bc
\caption{Derived quantities for $n_{\rm H}=0$ (collisionless) and $n_{\rm H}=10^{16}\ \mathrm{cm}^{-3}$: collisional factor $A_{u\ell}/(A_{u\ell}+\gamma^{(2)}_u)$, critical Hanle field $B_c$ (Eq.~\eqref{eq:Bc}), and zero-field limb polarization $(Q/I)_{B=0}$ per unit anisotropy ($\mathcal{H}=1$). For Na\,{\sc i}, the $Q/I$ entries use the coupled population of Eq.~\eqref{eq:na_population_solution}, whereas the displayed collisional factor does not include the population factor $\Pi_{\rm Na}$. Here $\gamma^{(2)}_u = \mathcal{R}^{(2)}_u$ for Na\,{\sc i} D$_2$ and $\gamma^{(2)}_u = \mathcal{D}^{(2)}_u$ for Sr\,{\sc i} 4607~\AA.}
\label{tab:derived}
\begin{tabular}{lcccccc}
\hline
 & \multicolumn{3}{c}{Collisionless ($n_{\rm H}=0$)} & \multicolumn{3}{c}{Collisional ($n_{\rm H}=10^{16}\ \mathrm{cm}^{-3}$)}\\
Line & $\dfrac{A_{u\ell}}{A_{u\ell}+\gamma^{(2)}_u}$ & $B_c$ (G) & $\dfrac{(Q/I)_{B=0}}{\mathcal{J}^2_0/\mathcal{J}^0_0}$ & $\dfrac{A_{u\ell}}{A_{u\ell}+\gamma^{(2)}_u}$ & $B_c$ (G) & $\dfrac{(Q/I)_{B=0}}{\mathcal{J}^2_0/\mathcal{J}^0_0}$ \\
\hline
Na\,{\sc i} D$_2$ & 1 & 5.25 & 0.530 & 0.32 & 16.2 & 0.151 \\
Sr\,{\sc i} 4607~\AA & 1 & 22.9 & 1.061 & 0.58 & 39.1 & 0.620 \\
\hline
\end{tabular}
\ec
\end{table}

\subsection{Microturbulent Hanle Depolarization}\label{subsec:hanle_res}

\begin{figure}[ht]
\centering
\includegraphics[width=0.75\textwidth]{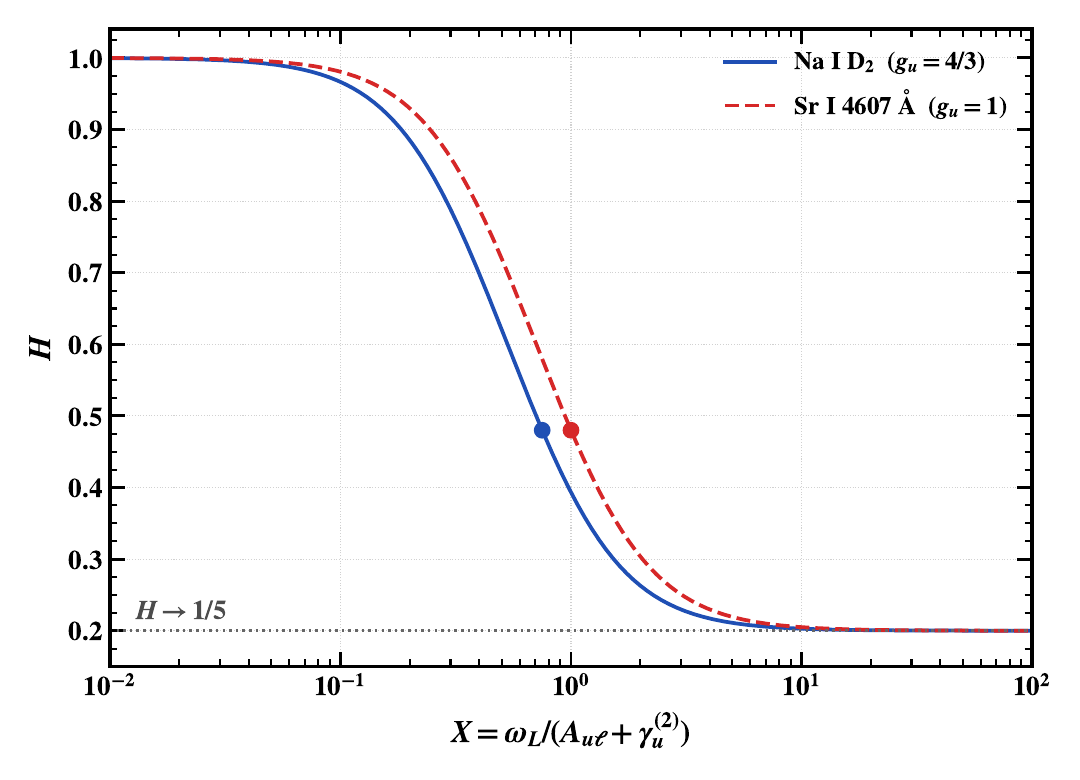}
\caption{Microturbulent Hanle depolarization factor $\mathcal{H}$ (Eq.~\eqref{eq:HanleFactors}) for Na\,{\sc i} D$_2$ (solid) and Sr\,{\sc i} 4607~\AA\ (dashed) as a function of the reduced field $\mathcal{X}$ (Eq.~\eqref{eq:X_lines}). Dots mark $\Gamma = g_u\mathcal{X} = 1$, and the horizontal dotted line marks the saturation value $\mathcal{H}(\infty) = 1/5$.}
\label{fig:hanle_factors}
\end{figure}

The field dependence of the fractional alignment (Eqs.~\eqref{eq:sigma_lines} and \eqref{eq:sigma_sr}) is contained entirely in $\mathcal{H}$. Figure~\ref{fig:hanle_factors} shows $\mathcal{H}_{\rm Na}$ and $\mathcal{H}_{\rm Sr}$ (Eq.~\eqref{eq:HanleFactors}) as functions of the reduced field $\mathcal{X}$. Because $\mathcal{H}$ depends only on $\Gamma = g_u\mathcal{X}$, the Na\,{\sc i} D$_2$ curve is the Sr\,{\sc i} curve shifted to smaller $\mathcal{X}$ by the factor $g_u = 4/3$. The point $\Gamma = 1$ ($\mathcal{H} = 0.48$) lies at $\mathcal{X} = 3/4$ for Na\,{\sc i} and at $\mathcal{X} = 1$ for Sr\,{\sc i}, on the steep part of the curves where the polarization is most sensitive to the field strength. For $\Gamma \gg 1$ both curves approach $1/5$.

\subsection{Critical Fields and the Role of Collisions}\label{subsec:Bc_res}

\begin{figure}[ht]
\centering
\includegraphics[width=\textwidth]{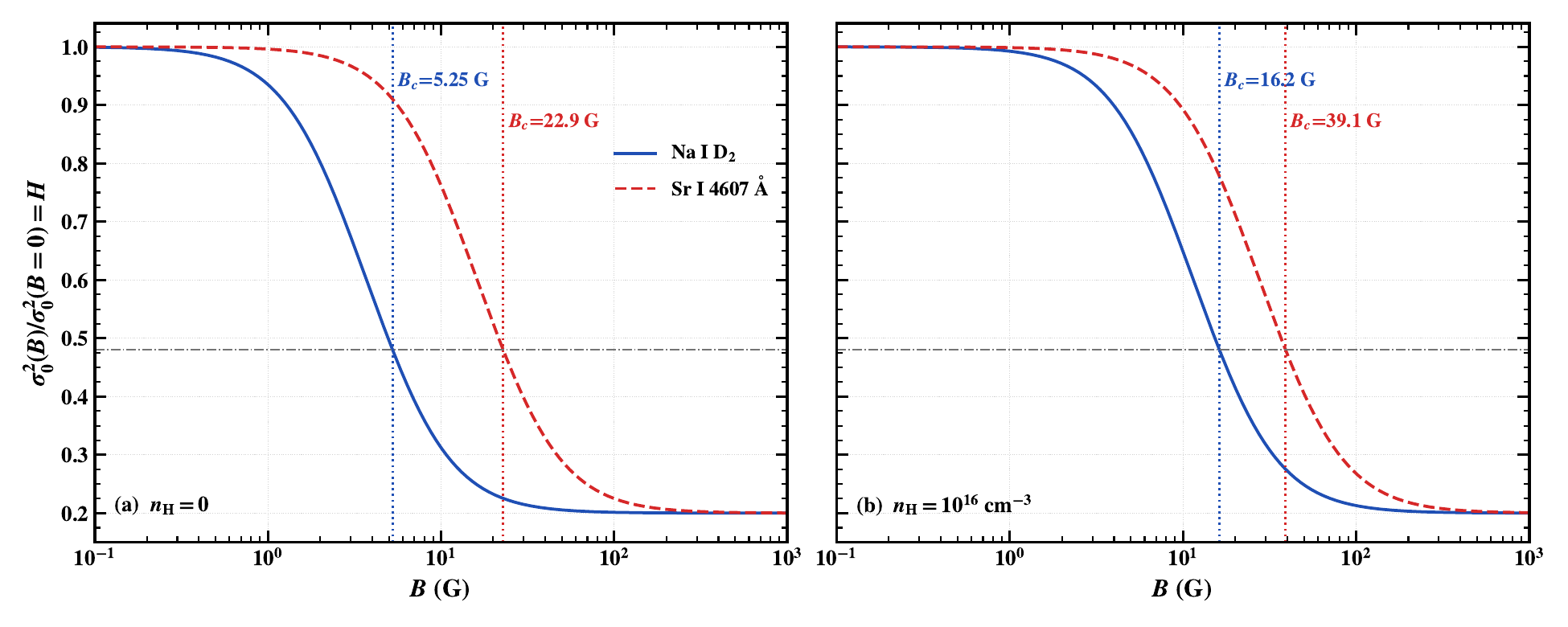}
\caption{Normalized fractional alignment $\sigma^2_0(B)/\sigma^2_0(B=0) = \mathcal{H}$ (Eq.~\eqref{eq:HanleFactors}), equal to the normalized $Q/I$ in the weak-polarization limit, as a function of the field strength (logarithmic scale) for Na\,{\sc i} D$_2$ (solid) and Sr\,{\sc i} 4607~\AA\ (dashed). (a) Collisionless case ($\gamma^{(2)}_u=0$); (b) collisional relaxation at $n_{\rm H}=10^{16}\ \mathrm{cm}^{-3}$ and $T=5800$~K (Table~\ref{tab:params}). Vertical dotted lines mark the critical fields; the horizontal dash-dotted line marks $\mathcal{H} = 0.48$.}
\label{fig:hanle_B}
\end{figure}

Without collisions ($\gamma^{(2)}_u = 0$), the alignment is relaxed only by radiative decay, with lifetimes $\tau = 1/A_{u\ell} = 16.2$~ns for Na\,{\sc i} $3p\,{}^2\mathrm{P}_{3/2}$ and $4.98$~ns for Sr\,{\sc i} $5s5p\,{}^1\mathrm{P}_1$. The Na\,{\sc i} upper level lives longer and has the larger Land\'e factor, so it responds to weaker fields. Equation~\eqref{eq:Bc} gives $B_c \simeq 5.25$~G for Na\,{\sc i} D$_2$ and $B_c \simeq 22.9$~G for Sr\,{\sc i} 4607~\AA\ (Table~\ref{tab:derived}); their ratio, $(A^{\rm Sr}_{u\ell} / A^{\rm Na}_{u\ell})(g_u^{\rm Na} / g_u^{\rm Sr}) \simeq 3.26 \times 1.33 \simeq 4.35$, combines the two effects (Fig.~\ref{fig:hanle_B}a).

Collisions with hydrogen shorten the lifetime of the alignment and move the Hanle-sensitive range to stronger fields. At $n_{\rm H} = 10^{16}\ \mathrm{cm}^{-3}$ and $T = 5800$~K, $B_c \simeq 16.2$~G for Na\,{\sc i} D$_2$ and $B_c \simeq 39.1$~G for Sr\,{\sc i} 4607~\AA\ (Table~\ref{tab:derived} and Fig.~\ref{fig:hanle_B}b). A $\pm 20\%$ change in the collisional rates moves these values within 14--18~G and 36--42~G. Collisions matter more for Na\,{\sc i}, where $\mathcal{R}^{(2)}_u / A_{u\ell} \simeq 2.09$, than for Sr\,{\sc i}, where $\mathcal{D}^{(2)}_u / A_{u\ell} \simeq 0.71$; they raise $B_c$ by a factor of 3.1 for Na\,{\sc i} D$_2$ and of 1.7 for Sr\,{\sc i} 4607~\AA. The two lines thus remain sensitive to different field ranges, but the gap between them narrows from a factor of 4.4 to a factor of 2.4.

\subsection{Sensitivity of the Alignment to Collisions}\label{subsec:collfactor}

Collisions also lower the amplitude of the alignment, through the collisional factor in Eqs.~\eqref{eq:sigma_lines} and \eqref{eq:sigma_sr}, and, for Na\,{\sc i}, through the population factor $\Pi_{\rm Na}$. At $n_{\rm H} = 10^{16}\ \mathrm{cm}^{-3}$ the collisional factor is 0.32 for Na\,{\sc i} D$_2$ and 0.58 for Sr\,{\sc i} 4607~\AA\ (Table~\ref{tab:derived}), so the Na\,{\sc i} alignment is the more strongly reduced. For the same anisotropy and the adopted D$_1$/D$_2$ pumping ratio, the ratio $(Q/I)_{\rm Sr}/(Q/I)_{\rm Na}$ of the zero-field polarizations grows from 2.0 without collisions to about 4.1 at $n_{\rm H} = 10^{16}\ \mathrm{cm}^{-3}$.

\begin{figure}[ht]
\centering
\includegraphics[width=0.75\textwidth]{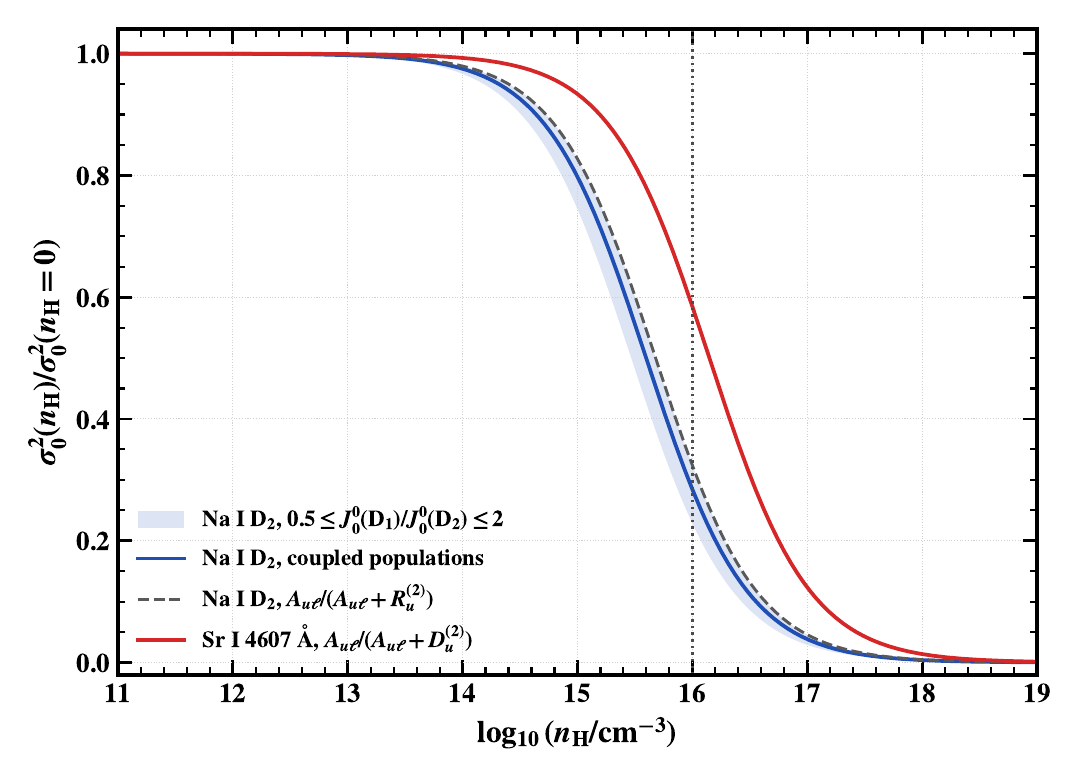}
\caption{Collisional reduction of the zero-field fractional alignment, $\sigma^2_0(n_{\rm H})/\sigma^2_0(n_{\rm H}=0)$, at $T=5800$~K. Na\,{\sc i} D$_2$: full reduction with the coupled populations for $\mathcal J^0_0(\nu_{\rm D_1})=\mathcal J^0_0(\nu_{\rm D_2})$ (blue solid), the same for $0.5\le\mathcal J^0_0(\nu_{\rm D_1})/\mathcal J^0_0(\nu_{\rm D_2})\le2$ (shaded band), and the collisional factor $A_{u\ell}/(A_{u\ell}+\mathcal R_u^{(2)})$ alone (gray dashed). Sr\,{\sc i} 4607~\AA: $A_{u\ell}/(A_{u\ell}+\mathcal D_u^{(2)})$ (red solid). The vertical dotted line marks $n_{\rm H}=10^{16}\,\mathrm{cm}^{-3}$.}
\label{fig:collisional_factor}
\end{figure}

Figure~\ref{fig:collisional_factor} shows the density dependence of the reduction, with the rates scaled linearly with $n_{\rm H}$ at fixed temperature, from $10^{11}$ to $10^{19}\ \mathrm{cm}^{-3}$. For Na\,{\sc i} it shows both the full reduction of the fractional alignment, computed with the coupled populations, and the collisional factor alone; the shaded band gives the full reduction for $0.5\le\mathcal J^0_0(\nu_{\rm D_1})/\mathcal J^0_0(\nu_{\rm D_2})\le2$. The collisional factor falls to 1/2, where collisional relaxation equals radiative decay, at $n_{\rm H} \simeq 4.8 \times 10^{15}\ \mathrm{cm}^{-3}$ for Na\,{\sc i} D$_2$ and at $n_{\rm H} \simeq 1.4 \times 10^{16}\ \mathrm{cm}^{-3}$ for Sr\,{\sc i} 4607~\AA. Above $n_{\rm H}\sim10^{17}\ \mathrm{cm}^{-3}$ collisions destroy most of the alignment: at $10^{17}\ \mathrm{cm}^{-3}$ the zero-field $Q/I$ is reduced to 4\% (Na\,{\sc i}) and 12\% (Sr\,{\sc i}) of its collisionless value, and at $10^{18}\ \mathrm{cm}^{-3}$ to 0.4\% and 1.4\%.  For the Na\,{\sc i} D-line cores, which form where $n_{\rm H}\sim10^{14}$--$10^{15}\ \mathrm{cm}^{-3}$ (Sect.~\ref{subsec:params}), the collisional depolarization of the D$_2$ upper-level alignment is weak (collisional factor 0.83--0.98), whereas for Sr\,{\sc i} 4607~\AA\ at $n_{\rm H}\sim10^{16}\ \mathrm{cm}^{-3}$ it is substantial.

\subsection{\texorpdfstring{Emergent $Q/I$}{Emergent Q/I}}\label{subsec:QI_res}

\begin{figure}[ht]
\centering
\includegraphics[width=\textwidth]{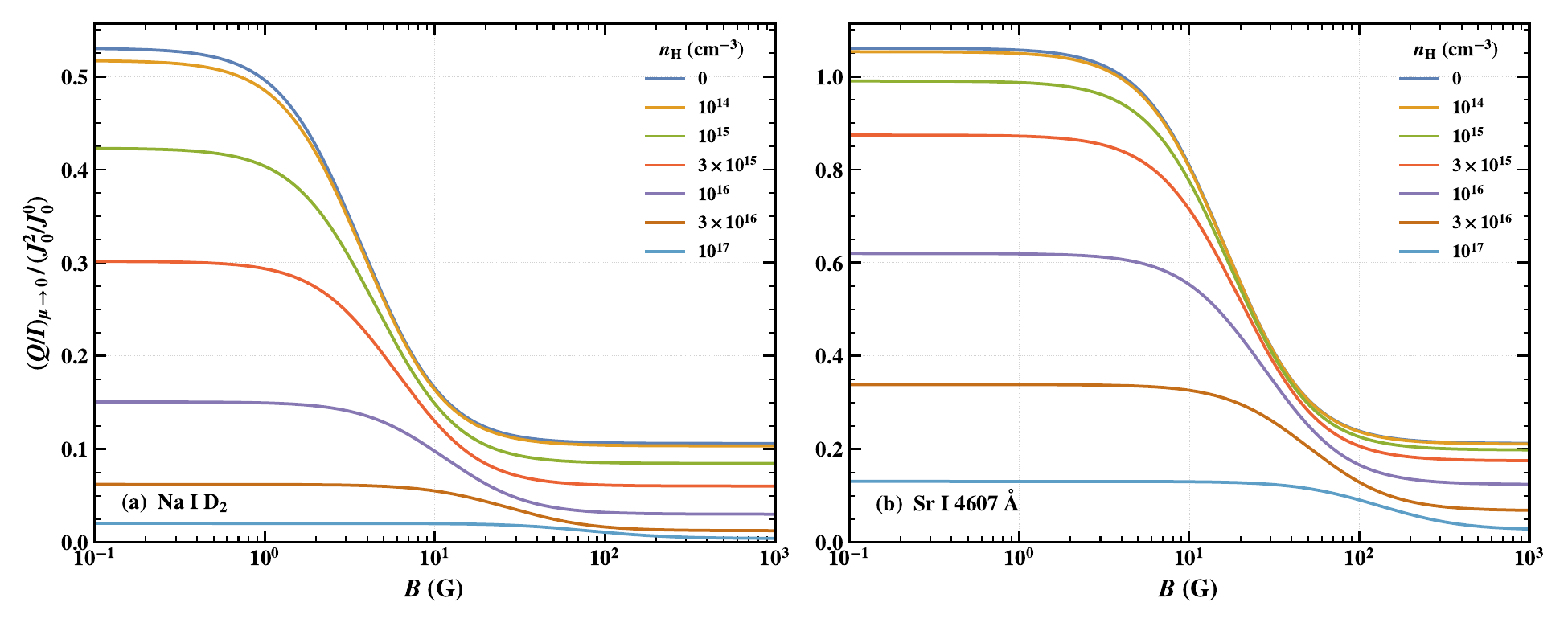}
\caption{Limb polarization $(Q/I)_{\mu\rightarrow0}$ per unit anisotropy $\mathcal{J}^2_0/\mathcal{J}^0_0$ (Eqs.~\eqref{eq:QI_weak_Na} and \eqref{eq:QI_weak_Sr}) as a function of the microturbulent field strength $B$, for the hydrogen densities indicated, at $T=5800$~K. (a) Na\,{\sc i} D$_2$, with the coupled fine-structure populations for $\mathcal J^0_0(\nu_{\rm D_1})=\mathcal J^0_0(\nu_{\rm D_2})$; (b) Sr\,{\sc i} 4607~\AA.}
\label{fig:QI_B}
\end{figure}

\begin{figure}[ht]
\centering
\includegraphics[width=0.75\textwidth]{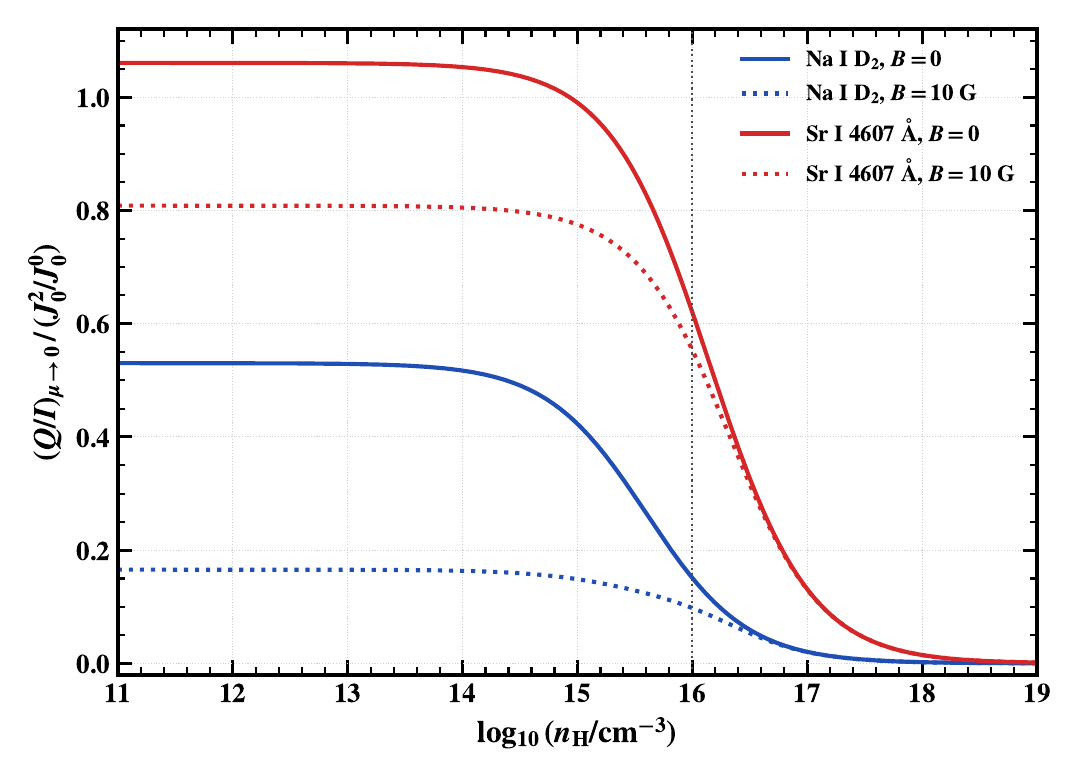}
\caption{Limb polarization $(Q/I)_{\mu\rightarrow0}$ per unit anisotropy as a function of the hydrogen density, at $T=5800$~K, for $B=0$ (solid) and a microturbulent field of $B=10$~G (dotted). Na\,{\sc i} D$_2$ (blue) is computed with the coupled fine-structure populations for $\mathcal J^0_0(\nu_{\rm D_1})=\mathcal J^0_0(\nu_{\rm D_2})$; Sr\,{\sc i} 4607~\AA\ in red. The vertical dotted line marks $n_{\rm H}=10^{16}\,\mathrm{cm}^{-3}$.}
\label{fig:QI_nH}
\end{figure}

Figures~\ref{fig:QI_B} and \ref{fig:QI_nH} combine the collisional, population, and Hanle factors into the weak-polarization limb polarization of Eqs.~\eqref{eq:QI_weak_Na} and \eqref{eq:QI_weak_Sr}, per unit anisotropy $\mathcal{J}^2_0/\mathcal{J}^0_0$ and for equal D$_1$ and D$_2$ mean intensities.

Figure~\ref{fig:QI_B} shows $Q/I$ as a function of $B$ for several hydrogen densities. Increasing $n_{\rm H}$ lowers the zero-field plateau and shifts the Hanle decrease to stronger fields. At every density, $Q/I$ falls to one fifth of its zero-field value in the saturated regime. For $n_{\rm H}\lesssim10^{14}\ \mathrm{cm}^{-3}$ the curves are close to the collisionless ones; at $10^{17}\ \mathrm{cm}^{-3}$ the signal of Na\,{\sc i} D$_2$ has almost disappeared, whereas Sr\,{\sc i} 4607~\AA\ still retains 12\% of its collisionless amplitude.

Figure~\ref{fig:QI_nH} shows $Q/I$ as a function of $n_{\rm H}$ for $B=0$ and $B=10$~G. Without collisions a 10~G field reduces $Q/I$ to 31\% of its zero-field value for Na\,{\sc i} D$_2$ ($\mathcal{H}_{\rm Na}=0.31$) but only to 76\% for Sr\,{\sc i} 4607~\AA. At $n_{\rm H}=10^{16}\ \mathrm{cm}^{-3}$ the same field gives $\mathcal{H}_{\rm Na}=0.65$ and $\mathcal{H}_{\rm Sr}=0.89$, i.e., $Q/I\simeq0.098$ and 0.553 per unit anisotropy. As $n_{\rm H}$ increases the $B=0$ and $B=10$~G curves merge, because collisional relaxation becomes fast compared with the Larmor precession and the Hanle effect of a fixed field is quenched ($\mathcal{H}>0.98$ for both lines at $10^{17}\ \mathrm{cm}^{-3}$). A given field is therefore best diagnosed in the layers where collisional relaxation does not exceed radiative decay by a large factor.

\subsection{Physical Interpretation and Scope of the Formulae}\label{subsec:interp}

The faster Hanle depolarization of Na\,{\sc i} D$_2$ follows from the atomic quantities in $\Gamma$ (Eq.~\eqref{eq:Gamma_def}). Its upper level lives longer than that of Sr\,{\sc i} 4607~\AA, so the field has more time to rotate the coherences before the atom decays, and its larger Land\'e factor ($g_u = 4/3$ against 1) speeds up the precession $g_u\omega_L$ at a given field. The smaller polarizability factor of Na\,{\sc i} D$_2$ ($w^{(2)} = 1/\sqrt{2}$ against 1) lowers the zero-field amplitude but does not enter $\mathcal{H}$, and so does not change the magnetic sensitivity. Sr\,{\sc i} 4607~\AA\ is therefore the stronger scattering-polarization line, and Na\,{\sc i} D$_2$ the more sensitive weak-field Hanle diagnostic.

Observations near the limb show a strong polarization peak in Sr\,{\sc i} 4607~\AA\ and a more structured $Q/I$ profile in Na\,{\sc i} D$_2$ \citep[e.g.,][]{Stenflo1980, Gandorfer2000, Gandorfer2002, Stenflo2001, Zeuner2022}.  DKIST/ViSP observations now resolve the Sr\,{\sc i} 4607~\AA\ scattering polarization at sub-arcsecond scales \citep{Zeuner2025, Zeuner2026}. Sr\,{\sc i} 4607~\AA\ has become a standard diagnostic of unresolved quiet-Sun fields \citep{FaurobertScholl1993, Trujillo2004, Shchukina2011}, whereas the solar Na\,{\sc i} D$_2$ line also depends on hyperfine structure, lower-level polarization, and partial frequency redistribution \citep[e.g.,][]{Stenflo2001, Landi2004}.  The polarization pattern across the D$_1$ and D$_2$ lines requires hyperfine structure and, according to \citet{AlsinaBallester2021}, the spectral structure of the incident radiation across the hyperfine components, rather than the ground-level polarization invoked by \citet{Landi1998}; the depolarization of the hyperfine-structured ground level by collisions with hydrogen is discussed by \citet{KerkeniBommier2002}. Our D$_2$ results, which exclude hyperfine structure and ground-level polarization, describe the fine-structure contribution to the upper-level alignment and its Hanle and collisional depolarization. For Sr\,{\sc i} 4607~\AA, complete frequency redistribution is adequate for modeling the Hanle sensitivity to unresolved fields \citep{Riva2026}, which supports the local treatment adopted here. The formulae derived here isolate the roles of the radiative lifetime, the Land\'e factor, the polarizability, and the collisional relaxation, including the rank-zero fine-structure population redistribution in Na\,{\sc i}, and can serve as analytical benchmarks for non-LTE polarized radiative-transfer codes.

\section{Conclusions}\label{sec:conclusions}

We have derived compact analytical expressions for the scattering polarization of Na\,{\sc i} D$_2$ and Sr\,{\sc i} 4607~\AA\ in the density-matrix formalism, including anisotropic radiative pumping, collisional depolarization and fine-structure population transfer, and an isotropic microturbulent Hanle effect. For both lines the microturbulent field multiplies the zero-field alignment by the same factor $\mathcal{H}(\Gamma)$ (Eq.~\eqref{eq:Hgeneral}), while collisions multiply it by $[A_{u\ell}/(A_{u\ell}+\mathcal{R}^{(2)}_u)]/\Pi_{\rm Na}$ for Na\,{\sc i} D$_2$, where $\Pi_{\rm Na}$ (Eq.~\eqref{eq:pop_factor}) accounts for the coupled $3p\,{}^2P_{3/2}$ population, and by $A_{u\ell}/(A_{u\ell}+\mathcal{D}^{(2)}_u)$ for Sr\,{\sc i} 4607~\AA\ (Eqs.~\eqref{eq:sigma_lines} and \eqref{eq:sigma_sr}). The treatment of Na\,{\sc i} includes explicit steady-state coupling of both upper fine-structure populations via $k=0$ collision terms and radiative excitation through D$_1$ and D$_2$; hyperfine structure and non-LTE polarized transfer remain outside this model, and inelastic collisions with electrons, which change the fractional alignment by less than about 1\% where the line cores form, are neglected. The main conclusions are as follows.

First, Sr\,{\sc i} 4607~\AA\ is the cleaner spin-zero reference case. Its transition has the maximum polarizability factor, $w^{(2)}=1$, and therefore produces a strong scattering-polarization signal for a given radiation anisotropy: without collisions its zero-field $Q/I$ is twice that of Na\,{\sc i} D$_2$.

Second, Na\,{\sc i} D$_2$ is the more sensitive weak-field Hanle diagnostic. Its upper level has a longer lifetime and a larger Land\'e factor than the upper level of Sr\,{\sc i} 4607~\AA. As a result, the critical collisionless Hanle field is about $5.25$~G for Na\,{\sc i} D$_2$, compared with about $22.9$~G for Sr\,{\sc i} 4607~\AA.

Third, depolarizing collisions reduce the zero-field alignment and shift the magnetic sensitivity range to higher field strengths. At $n_{\rm H}=10^{16}\,\mathrm{cm}^{-3}$, representative of the layers where Sr\,{\sc i} 4607~\AA\ forms, the critical fields become about $16.2$~G for Na\,{\sc i} D$_2$ and about $39.1$~G for Sr\,{\sc i} 4607~\AA, and the collisional factors are 0.32 and 0.58, respectively. The self-consistent Na\,{\sc i} population correction reduces its effective fractional-alignment factor to 0.284 and its zero-field $Q/I$ coefficient to 0.151 per unit radiation anisotropy. At $n_{\rm H}=10^{17}\ \mathrm{cm}^{-3}$ the zero-field $Q/I$ falls to 4\% (Na\,{\sc i}) and 12\% (Sr\,{\sc i}) of its collisionless value, and the Hanle effect of a 10~G field is quenched.  In the lower-density layers where the Na\,{\sc i} D-line cores form, $n_{\rm H}\sim10^{14}$--$10^{15}\ \mathrm{cm}^{-3}$, the collisional depolarization of the D$_2$ upper-level alignment is weak.

Finally, the two lines provide complementary diagnostic information. Sr\,{\sc i} 4607~\AA\ provides a clean, high-polarizability reference case for photospheric Hanle diagnostics, whereas Na\,{\sc i} D$_2$ is more sensitive to weaker magnetic fields and to the collisional relaxation of atomic alignment. Combined with non-LTE line-formation modeling, a joint analysis of both lines can therefore help separate magnetic depolarization from collisional depolarization and from line-formation effects.

\begin{acknowledgements}
We thank the Department of Astronomy and Space Science at King Abdulaziz University for its support. 
\end{acknowledgements}

\end{document}